\documentclass[11pt,a4paper]{article}
\usepackage[utf8]{inputenc}
\usepackage[T1]{fontenc}
\usepackage{lmodern,textcomp}
\usepackage[margin=2.5cm]{geometry}
\usepackage{amsmath,amssymb}
\usepackage{graphicx}
\usepackage{booktabs,array,calc}
\usepackage[font=small,labelfont=bf,labelsep=period]{caption}
\usepackage{cite}
\usepackage[hidelinks]{hyperref}
\usepackage{microtype}
\newcommand{\real}[1]{#1}
\title{Connectome-guided qubit layout for a quantum generative model of brain activity}
\author{Milan Nemy$^{1,2}$}
\date{}

\begin{document}
\maketitle
\vspace{-2em}
\begin{center}
\small
$^{1}$ Department of Cognitive Systems and Neurosciences, Czech Institute of Informatics, Robotics and Cybernetics, Czech Technical University in Prague, Prague, Czech Republic\\[0.5ex]
$^{2}$ Division of Clinical Geriatrics, Center for Alzheimer Research, Department of Neurobiology, Care Sciences and Society, Karolinska Institutet, Stockholm, Sweden\\[0.5ex]
E-mail: \href{mailto:milan.nemy@cvut.cz}{milan.nemy@cvut.cz}
\end{center}

\begin{abstract}
\noindent Near-term quantum processors couple each qubit to at most four neighbours, and a generative model that runs without routing can therefore represent only a small, fixed set of pairwise interactions. Which variables are placed on neighbouring qubits then becomes the central modelling decision. We show that independent prior knowledge about the data can guide this decision, using the human brain as a test case: white-matter connectivity measured by diffusion MRI determines which brain regions are assigned to coupled qubits in a quantum generative model of their resting-state functional MRI co-activation. Instantaneous quantum polynomial circuits were trained classically on 120 subjects of the Human Connectome Project and sampled on two IBM processors (156-qubit Heron, 120-qubit Nighthawk) with one two-qubit gate per coupler, up to 100 qubits and 300 CZ gates, without error mitigation. In three configurations (34 brain areas on Heron; 34 areas and 100 regions on Nighthawk) the connectome-guided layout reproduced 14.8\%, 24.3\% and 12.6\%, respectively, of the pairwise co-activation variance of 60 held-out subjects, against a mean of 5.3\%, 5.2\% and 1.2\% for random layouts on the same qubits, and outperformed every one of thirty random controls. A comparison of layout rules at 100 qubits showed that the gain is not merely geometric: layouts guided by streamline counts outperformed layouts guided by streamline length (12.5\% against 9.6\%), and adding homotopic connections raised the explained share to 15.8\%. Hardware results followed classical predictions (correlation of 0.98 to 0.99 in every configuration), and the ordering of layout rules replicated in a second parcellation with 200 regions. We derive three structural properties of these circuits that explain why layout governs their performance. The circuits are classically simulable and no quantum advantage is claimed. The results establish data-informed layout as a design principle for quantum generative models of scientific data.
\end{abstract}

\section{Introduction}

Generative models built from parameterised quantum circuits, known as Born machines, define a probability distribution over bit strings through the measurement statistics of a quantum state \cite{r1}. A recent line of work has removed the main practical obstacle to their use: for instantaneous quantum polynomial (IQP) circuits, expectation values of Pauli-Z words can be estimated efficiently on a classical computer \cite{r2}; the model can therefore be trained classically and the quantum processor is needed only to draw samples \cite{r3,r4}. Such models have since been sampled on superconducting processors at 28--153 qubits for random-graph generation \cite{r5}, at 64 qubits for calorimeter images with circuits compiled to the native coupling graph \cite{r6}, and at sizes beyond the number of available qubits through noise injection, which decomposes the circuit into smaller clusters \cite{r7}.

These demonstrations share a constraint that has received little attention as a modelling question. Two-qubit gate errors limit current devices to a few hundred entangling gates, and each qubit is coupled to at most three or four neighbours. A circuit that avoids routing can therefore place a parameterised interaction on at most one pair of variables per coupler: for 100 variables on a lattice with 150 couplers, that is 150 of the 4\,950 pairs of variables. Which variables are placed on neighbouring qubits is then the dominant modelling decision, yet in existing work the assignment follows the natural order of the data (pixels, graph edges) or is left to the compiler. Circuit structures informed by the problem or by similarities in the data have been proposed and studied in simulation \cite{r8,r9}. Whether prior knowledge about the data can determine the assignment, and whether the benefit persists under hardware noise, has to our knowledge not been tested with matched controls.

The human brain offers a well-defined test case. Diffusion MRI tractography gives an estimate of the white-matter connections between cortical regions, and resting-state functional MRI (rs-fMRI) gives the statistical dependencies between the activity of the same regions. The two are related but far from identical: structural connectivity explains a limited share of functional connectivity, more for directly connected pairs and less at fine parcellations \cite{r10,r11,r12,r13}, streamline counts are imperfect measures of connection strength \cite{r14,r15}, and the homotopic connections between corresponding regions of the two hemispheres are estimated poorly \cite{r12}. Binarised rs-fMRI activity has been described extensively with pairwise models: the pairwise maximum-entropy (Ising) model reproduces the pattern statistics of small sets of regions \cite{r16,r17}, and event-based descriptions retain most of the information in functional connectivity \cite{r18,r19}. This raises a natural question for a hardware-limited model, namely whether anatomy can indicate which region pairs to couple when only a few dozen pairs can be coupled.

We study this question with a controlled hardware experiment. IQP circuits are trained on co-activation statistics of 120 subjects, with regions assigned to qubits such that the summed structural connectivity of the coupled region pairs is maximal, and are compared with ten random layouts on the same physical qubits and couplers, so that circuit shape, depth, gate count and device noise are identical and only the assignment differs. The outcome is the share of pairwise co-activation variance of 60 held-out subjects that the samples reproduce. Experiments were run on two IBM processors with different coupling graphs, at 34 and 100 regions.

We make four contributions. (1) We present a controlled demonstration of data-informed layout on hardware: in three configurations on two processors, at 34 and 100 qubits, the connectome-guided layout outperformed every random layout on identical qubits and couplers. (2) We show that the benefit of the anatomical prior is not explained by spatial proximity alone: in a comparison of layout rules at 100 qubits, layouts guided by streamline counts outperformed layouts guided by streamline length, homotopic connections added a further gain, and the ordering replicated classically in a second parcellation with 200 regions. (3) We derive three structural properties of IQP Born machines that explain why layout governs performance: a gate between two measured qubits creates a correlation only through the imbalance of their marginals, correlations do not propagate along chains of gates, and unmeasured qubits alone give only classical mixtures of independent variables. (4) We provide a reproducible benchmark with scientific data: hardware results agree with classical predictions, all circuits, raw measurement outcomes and analysis code are public, and classical reference models provide a reference for a coupler-limited model.

We do not claim a quantum advantage. The brain serves here as a data source with rich, independently measured structural prior knowledge, and the present study quantifies the benefit of such knowledge on a device with a few hundred usable gates.

\section{Methods}

The study comprised four steps (figure 1). (1) Regional rs-fMRI signals were converted to binary activity patterns with one bit per brain region and volume. (2) A quantum circuit with one qubit per region was trained on a classical computer. A qubit is the elementary unit of a quantum processor and returns 0 or 1 when it is measured; a quantum circuit is a sequence of operations (gates) on the qubits, here with adjustable parameters. The parameters were trained to reproduce two statistics of the binary patterns of a group of training subjects: how often each region is active, and how often each pair of regions is active in the same volume. (3) The trained circuit was executed repeatedly on a quantum processor. Each execution, termed a shot, ends with a measurement of all qubits and returns one bit string with one bit per region. (4) Pairwise correlation coefficients computed from these bit strings were compared with those computed from the rs-fMRI of a separate group of test subjects. Two-qubit gates, which generate statistical dependence between two bits, were applied only to pairs of qubits that are directly connected on the processor; such a connection is termed a coupler. The assignment of brain regions to qubits, termed the layout, therefore determines which pairs of regions receive a gate. The structural connectome obtained from diffusion MRI was used only to choose the layout and entered neither the training nor the evaluation.

\begin{figure}[htbp]
\centering
\includegraphics[width=\linewidth]{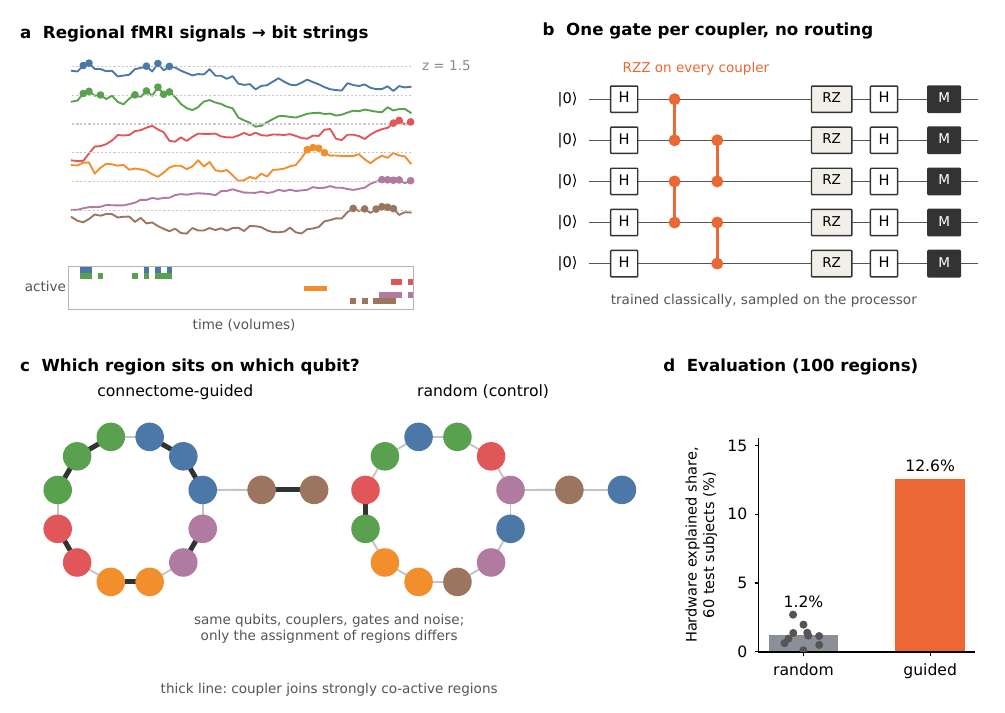}
\caption{\textbf{Design of the study.} (a) Regional rs-fMRI signals are binarised: a region is active in a volume when its z-score exceeds 1.5; each volume is thus a bit string. (b) The generative model is an IQP circuit with one RZZ gate on every coupler of a fixed patch of qubits, trained classically and sampled on the processor. (c) The only free choice is the assignment of regions to qubits. The connectome-guided layout places structurally connected regions on couplers; controls are random layouts on the same qubits and couplers. (d) Outcome measure: explained share, computed from the pairwise correlation coefficients of the bit strings of a circuit and of the rs-fMRI of the 60 test subjects (hardware explained share on ibm\_berlin at 100 regions; bars, connectome-guided layout and mean of the ten random layouts; dots, individual random layouts). Panels (a)--(c) are schematic.}
\label{fig:1}
\end{figure}

\subsection{Data}

Two public EBRAINS datasets derived from the Human Connectome Project (HCP) young-adult cohort \cite{r20} were used: parcellated resting-state BOLD time series (v1.0 \cite{r21}) and structural connectomes (v1.1 \cite{r22}) of 200 healthy subjects, described in \cite{r23}. The rs-fMRI dataset comprises four runs of 1\,200 volumes per subject (repetition time 0.72 s), processed by the dataset authors from HCP data that had passed the minimal preprocessing pipelines \cite{r24} and denoising with ICA-FIX \cite{r25}. The structural connectomes were obtained by the dataset authors from probabilistic whole-brain tractography (MRtrix3, multi-shell multi-tissue constrained spherical deconvolution, 10 million streamlines) and give the streamline count and the mean streamline length for each pair of regions. Both datasets were used in the Schaefer parcellation with 100 regions and 17 networks \cite{r26,r27}.

The subjects were split once, with a fixed random seed, into 20 pilot, 120 training and 60 test subjects. The pilot subjects were used for all decisions on the binary representation of the rs-fMRI signals. The training subjects provided the targets of circuit training. The test subjects were not used for circuit training or for the construction of the layouts; the outcome measures and the analyses of appendices A and C were computed from them. The layout rules (b)--(e) of section 2.5 were, however, defined after the results of the count-based layouts on the test subjects had been seen; the comparison of the rules was therefore repeated in a second parcellation (section 2.8).

\subsection{Preprocessing and binarisation}

Each run was linearly detrended, the mean signal over all regions was regressed out (global signal regression), and each regional signal was z-scored within the run. A region was defined as active in a volume when its z-score exceeded 1.5, which was the case in 6.8\% of all combinations of region and volume at both spatial resolutions defined below (test subjects). Each volume was thereby represented by a bit string with one bit per region (1, active; 0, inactive). The proportion of volumes in which a region is active is referred to as its activity rate.

Two spatial resolutions were analysed. The first consists of the 100 regions of the parcellation. The second consists of 34 areas. For each area the regional signals of one of the 17 networks within one hemisphere were averaged without weighting; detrending, global signal regression (with the mean of the 34 area signals as the global signal) and z-scoring were then applied to the area signals. Where no distinction is required, the term region refers to both. For the structural connectome of the 34 areas, the streamline counts of each subject were summed over the pairs of constituent regions, and the streamline length between two areas was the mean of the lengths of the constituent region pairs, weighted by their mean streamline counts. Homotopic pairs were defined at 34 areas as the two areas with the same network label in opposite hemispheres (17 pairs), and at 100 regions as two regions with identical labels in opposite hemispheres (41 pairs; 18 regions have no such counterpart).

Gaussian surrogate signals for the analysis in appendix A were generated by multivariate phase randomisation with amplitude adjustment \cite{r28,r29}, which preserves the marginal distributions of the regional signals and, approximately, their covariance and power spectra.

\subsection{Model and structural properties}

The generative model is a quantum circuit of the instantaneous quantum polynomial (IQP) type, in which all parameterised gates commute with each other, with \(n\) qubits, one per region. A measured 1 was interpreted as an active region. A measurement of all qubits at the end of the circuit returns a bit string of length \(n\), and repeated executions of the same circuit return bit strings drawn from a fixed probability distribution, which is determined by the parameters of the circuit. The circuit has two kinds of parameters: one angle \(\theta_{i}\) for each qubit \(i\), and one angle \(\Theta_{ij}\) for each pair of qubits \((i,j)\) to which a two-qubit gate is applied. Such a pair is referred to as a coupled pair, and the two qubits of a coupled pair are referred to as neighbours. Circuits with additional qubits that are not measured are considered in remark 3. In circuit notation, the circuit is \(H^{\otimes n}\, D(\theta,\Theta)\, H^{\otimes n}\) applied to the initial state \(|0\ldots 0\rangle\), where \(H\) is the Hadamard gate and \(D = \exp\left( i\sum\theta_{i}Z_{i} + i\sum\Theta_{ij}Z_{i}Z_{j} \right)\) is diagonal. \(Z_{i}\) is the Pauli-Z operator of qubit \(i\), which takes the value +1 for outcome 0 and $-$1 for outcome 1.

The statistics of the bit strings can be computed on a classical computer. For a set \(a\) of qubits, let \(Z_{a}\) denote the product of \(Z_{i}\) over the qubits \(i \in a\). Its expectation value has a closed form as an average over uniformly random auxiliary bit strings \(x\) \cite{r2,r4}; these are variables of the computation and are distinct from the bit strings returned by the circuit:

\begin{equation}
\langle Z_{a}\rangle = \mathbb{E}_{x \in \{ 0,1\}^{n}}\prod_{i \in a}\cos\left( 2\theta_{i} + 2\sum_{k \notin a}\Theta_{ik}\,( - 1)^{x_{k}} \right)
\end{equation}

The mean \(\langle Z_{i}\rangle\) is obtained with \(a = \{ i\}\) and the pair moment \(\langle Z_{i}Z_{j}\rangle\) with \(a = \{ i,j\}\); the activity rate of region \(i\) is \(\left( 1 - \langle Z_{i}\rangle \right)/2\). Only gates that act on exactly one qubit of the set \(a\) contribute to this expression; the same rule underlies Pauli propagation in these circuits \cite{r30}. Three consequences of this expression determine which correlations a circuit with few coupled pairs can produce. They are stated below as remarks, and proofs are given in appendix B.

\textbf{Remark 1 (a gate between two measured qubits produces a covariance only through their means).} The gate between measured qubits \(i\) and \(j\) does not change the pair moment \(\langle Z_{i}Z_{j}\rangle\); its only effect on this pair is to reduce the two means \(\langle Z_{i}\rangle\) and \(\langle Z_{j}\rangle\) by the factor \(\cos 2\Theta_{ij}\). The covariance \(\langle Z_{i}Z_{j}\rangle - \langle Z_{i}\rangle\langle Z_{j}\rangle\) changes as a consequence. If \(i\) and \(j\) share no neighbour, the covariance is \(a_{i}a_{j}\sin^{2}2\Theta_{ij}\), where \(a_{i}\) is the mean that qubit \(i\) would have without this gate (\(\cos 2\theta_{i}\) if it has no other gate). The covariance is therefore zero for any gate angle when one of the two regions is active in half of the bit strings (\(a_{i} = 0\)), and it is positive and can be large when both regions are mostly inactive.

\textbf{Remark 2 (no propagation along chains).} If qubits \(i\) and \(j\) are not coupled to each other and no third qubit is coupled to both, their correlation is exactly zero, irrespective of the rest of the circuit. Correlations exist only between qubits that are coupled or share a neighbour. In the terminology of quantum circuits, this property is the light cone of a single layer of commuting gates, known from depth-one QAOA \cite{r31}.

\textbf{Remark 3 (unmeasured qubits alone give classical mixtures).} A circuit may contain additional qubits that are not assigned to a region and are not measured. If measured qubits are coupled only to unmeasured ones, the distribution of the bit strings is an equal-weight mixture of \(2^{H}\) product distributions, where \(H\) is the number of unmeasured qubits. This follows from the mixture representation of IQP circuits with hidden units, that is, unmeasured qubits \cite{r32,r33}.

The remarks determined three design decisions. First, according to remark 1 the covariance produced by a gate between two measured qubits is zero when a region is active half of the time and increases as both regions become mostly inactive. The rs-fMRI signals were therefore binarised with a high threshold (section 2.2), at which a region is active in 6.8\% of volumes. Second, additional unmeasured qubits, each coupled to the two qubits of one region pair, provided no benefit in simulation (appendix C), and all circuits run on hardware therefore contained measured qubits only. Third, according to remark 2 the correlations that a circuit can produce are determined by the set of region pairs that are assigned to coupled qubits or share a neighbour, that is, by the layout. A measure of layout quality that requires no trained circuit, the coupler share, follows from this property and is defined in section 2.8.

\subsection{Classical training}

The angles of each circuit were determined on a classical computer. The targets were the means \(\mu_{i}\) and the pair moments \(C_{ij}\) of the binary rs-fMRI patterns of the 120 training subjects, with active coded as $-$1 and inactive as +1 as for \(Z_{i}\). The corresponding quantities of the circuit, \(\langle Z_{i}\rangle\) and \(\langle Z_{i}Z_{j}\rangle\), were estimated by Monte Carlo averaging of equation (1) over uniformly random bit strings; the estimator was implemented in JAX (code in the repository). Training minimised the loss

\begin{equation}
L(\theta,\Theta) = \frac{1}{n(n - 1)}\sum_{i \neq j}(\langle Z_{i}Z_{j}\rangle - C_{ij})^{2} + w\,\frac{1}{n}\sum_{i}(\langle Z_{i}\rangle - \mu_{i})^{2},\quad\quad w = 5
\end{equation}

The first sum runs over all pairs of regions, coupled or not, and the second over all regions. At each training step the loss was estimated without bias from two independent batches of 1\,024 random bit strings, each squared residual being replaced by the product of the residuals obtained from the two batches. The means were given a larger weight for two reasons: the correlation produced by a gate depends on the means of the two qubits (remark 1), and the outcome measure is normalised by the activity rates (section 2.7). The weight \(w = 5\) was the same for all circuits. The angles were updated with the Adam rule for 3\,000 steps, with a learning rate that decayed geometrically from 0.02 to 0.001. Single-qubit angles were initialised to reproduce the target means, with a small random perturbation (standard deviation 0.02), and each pair angle was initialised as the mean of two draws from a zero-mean normal distribution with a standard deviation of 0.05 or 0.15; of the two resulting fits, the one with the lower sum of the root-mean-square errors of the covariances and of the means with respect to the training targets was retained. For binary data this loss is closely related to the maximum mean discrepancy used in \cite{r4} with a kernel restricted to one- and two-body terms.

On a quantum processor, errors of the gates and of the measurement alter the bit strings; these errors are referred to as hardware noise. For every trained circuit, the activity rates and pairwise correlation coefficients (section 2.7) expected in the absence of hardware noise were computed with the same estimator from 400\,000 random bit strings (200\,000 in the robustness analysis of section 3.5). They are referred to as the noise-free prediction of the circuit.

\subsection{Circuit structure, device patches and layouts}

\emph{Circuit structure.} On a superconducting processor a two-qubit gate can be applied directly only to two qubits that are connected by a coupler, and each qubit has at most three (ibm\_aachen) or four (ibm\_berlin) couplers. A gate between two qubits without a common coupler must be replaced by the compiler with a sequence of additional gates (routing). The number of gates added by routing depends on the pairs that receive a gate; circuits with different gate pairs would therefore be subject to different amounts of hardware noise, and the number of gates increases with the number of regions (appendix C). Routing was avoided by taking the structure of the circuit from the device. A connected set of \(n\) physical qubits, termed a patch, was selected, and the circuit contained one parameterised two-qubit gate (an RZZ rotation, which implements the term \(\Theta_{ij}Z_{i}Z_{j}\) of section 2.3) on each coupler of the patch that satisfied the error thresholds given below and no other two-qubit gate. All circuits on a patch thereby had the same qubits, the same couplers and the same number of parameterised gates.

\emph{Patch selection.} Two processors were used: ibm\_aachen (156 qubits; heavy-hex coupling graph, in which a qubit has at most three couplers) and ibm\_berlin (120 qubits; square-lattice coupling graph, in which a qubit has at most four couplers). For each processor the calibration data at the time of circuit construction were read, and qubits with a readout error above 5\% or a single-qubit gate error above 1\% and couplers with a two-qubit gate error above 3\% were excluded. From every remaining qubit a connected patch of \(n\) qubits was grown greedily: at each step the neighbouring qubit with the most couplers into the patch was added (ties: lowest sum of the mean two-qubit gate error of these couplers and the readout error of the qubit). The patch with the most internal couplers was retained (ties: lowest sum of the readout errors of the qubits and twice the two-qubit gate errors of the internal couplers). The 34-qubit patch had 36 couplers on ibm\_aachen and 50 couplers on ibm\_berlin, and the 100-qubit patch on ibm\_berlin had 150 couplers. A circuit thus contained a gate for 36 or 50 of the 561 pairs of areas at 34 areas, and for 150 of the 4\,950 pairs of regions at 100 regions.

\emph{Layouts and layout rules.} With the patch fixed, the only remaining choice is the layout, a one-to-one assignment of regions to the qubits of the patch (figure 1). Let \(E\) be the set of couplers of the patch, \(q(i)\) the qubit assigned to region \(i\), and \(w_{ij}\) a symmetric weight between regions \(i\) and \(j\). A guided layout maximises the sum of the weights over the region pairs assigned to coupled qubits,

\begin{equation}
F(q) = \sum_{i < j}w_{ij}\,\mathbf{1}\left\lbrack \left( q(i),q(j) \right) \in E \right\rbrack
\end{equation}

The maximisation was performed by simulated annealing over swaps of two assignments (400 sweeps, linear cooling), and each layout run on hardware is the best of five annealing runs. Five definitions of the weight, referred to as layout rules, were used: (a) the count-based rule, where \(w_{ij}\) is the mean over all subjects of log(1 + streamline count); (b) the proximity rule, where \(w_{ij}\) is the negative mean streamline length; (c) the count $\times$ length rule, where \(w_{ij}\) is the mean over subjects of log(1 + count $\times$ length / median length), with the length of a pair taken as the mean over the subjects in which the pair has streamlines and the median taken over all region pairs; (d) the length-standardised rule, which is weight (a) standardised within 20 bins of streamline length; and (e) the homotopic rule, which is weight (a) with the weight of the homotopic pairs of section 2.2 set to twice the maximum of weight (a). Every pair of regions had streamlines in at least one subject. Layouts are named after their rule (count-based layout, proximity layout, and so forth), and a layout obtained with any of the rules is referred to as a guided layout. On each patch, the count-based layout that was compared with the random layouts is referred to as the connectome-guided layout (figure 2).

\begin{figure}[htbp]
\centering
\includegraphics[width=\linewidth]{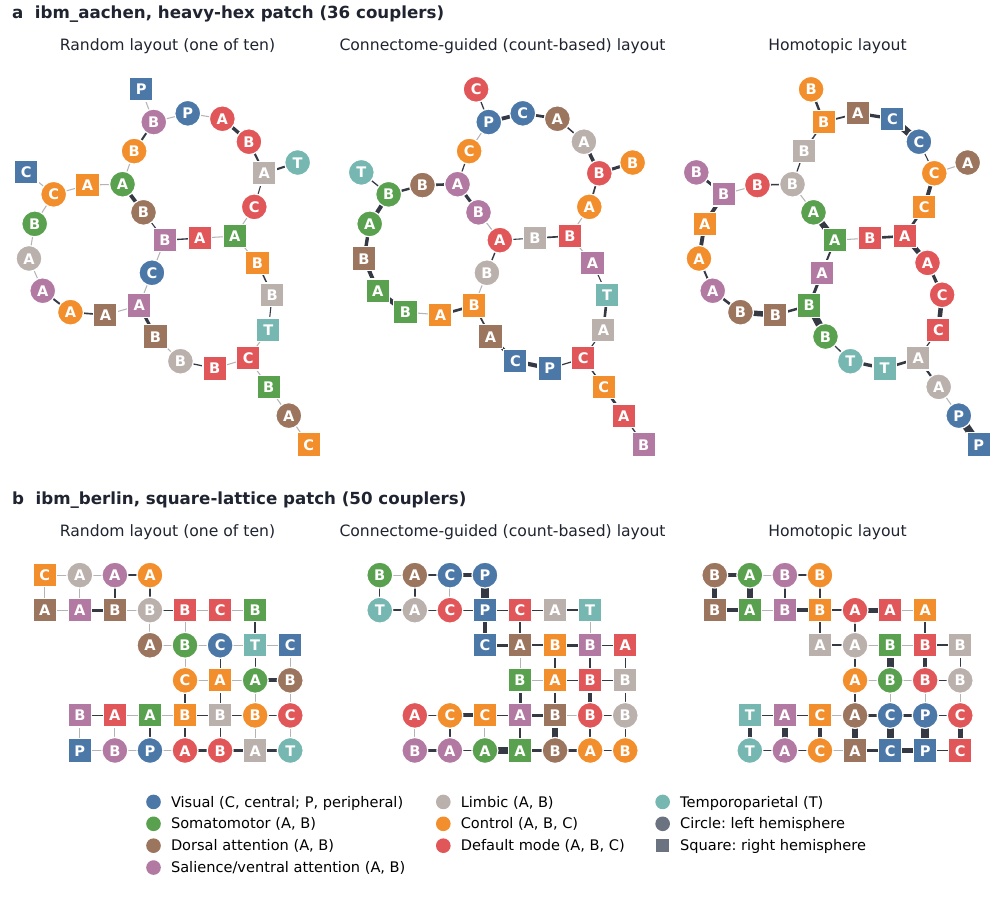}
\caption{\textbf{Layouts on the two 34-qubit patches.} Physical qubits of (a) the heavy-hex patch of ibm\_aachen (36 couplers) and (b) the square-lattice patch of ibm\_berlin (50 couplers), with the area assigned to each qubit, coloured by network family (legend) and labelled with the subnetwork and drawn as a circle (left hemisphere) or a square (right hemisphere), for a random layout, the connectome-guided (count-based) layout and the homotopic layout. Line width: pairwise correlation coefficient of the two areas in the rs-fMRI of the test subjects (positive values; thin grey lines, coefficients of zero or below). The legend gives the subnetworks of each network family.}
\label{fig:2}
\end{figure}

\emph{Controls.} The controls were ten uniformly random layouts on the same patch. A random layout has the same physical qubits, the same couplers and the same number of parameterised gates as a guided layout on that patch; the two differ only in the region assigned to each qubit. The angles were trained separately for every layout (section 2.4).

\emph{Configurations and comparisons.} Circuits were run in three configurations of processor and spatial resolution: ibm\_aachen (IBM Heron r3) with 34 areas, ibm\_berlin (IBM Nighthawk r1) with 34 areas and ibm\_berlin with 100 regions (table 1). Two comparisons were made in each configuration. In the comparison of guided and random layouts, the circuit with the connectome-guided layout was compared with the ten circuits with random layouts. In the comparison of layout rules, layouts obtained with different rules were compared on the same patch. At 34 areas each of the five rules was represented by one layout. At 100 regions the count-based rule and the proximity rule were each represented by four layouts from separate searches (each the best of five annealing runs), in order to separate the effect of the rule from the effect of the particular layout returned by a search; the homotopic rule and the length-standardised rule were represented by one layout each, and the count $\times$ length rule was not run. The twelve circuits of this comparison were executed together. They included the connectome-guided layout as one of the four count-based layouts and two of the ten random layouts (the first, and the one with the highest noise-free explained share, defined in section 2.7).

\begin{table}[htbp]
\small
\caption{Configurations of processor and spatial resolution, and the circuits run in each. All circuits of a configuration used the same patch. CZ gates: number of controlled-Z gates of a circuit after compilation (section 2.6). At 34 areas the layout of rule (a) in the comparison of layout rules is the connectome-guided layout.}\label{tab:1}
\begin{tabular}{@{}
  >{\raggedright\arraybackslash}p{(\columnwidth - 12\tabcolsep) * \real{0.1429}}
  >{\raggedright\arraybackslash}p{(\columnwidth - 12\tabcolsep) * \real{0.0971}}
  >{\raggedright\arraybackslash}p{(\columnwidth - 12\tabcolsep) * \real{0.1224}}
  >{\raggedright\arraybackslash}p{(\columnwidth - 12\tabcolsep) * \real{0.1266}}
  >{\raggedright\arraybackslash}p{(\columnwidth - 12\tabcolsep) * \real{0.0972}}
  >{\raggedright\arraybackslash}p{(\columnwidth - 12\tabcolsep) * \real{0.1840}}
  >{\raggedright\arraybackslash}p{(\columnwidth - 12\tabcolsep) * \real{0.2297}}@{}}
\toprule\noalign{}
\begin{minipage}[b]{\linewidth}\raggedright
Configuration
\end{minipage} & \begin{minipage}[b]{\linewidth}\raggedright
Qubits
\end{minipage} & \begin{minipage}[b]{\linewidth}\raggedright
Couplers
\end{minipage} & \begin{minipage}[b]{\linewidth}\raggedright
CZ gates
\end{minipage} & \begin{minipage}[b]{\linewidth}\raggedright
Shots per circuit
\end{minipage} & \begin{minipage}[b]{\linewidth}\raggedright
Guided versus random layouts
\end{minipage} & \begin{minipage}[b]{\linewidth}\raggedright
Comparison of layout rules
\end{minipage} \\
\midrule\noalign{}
ibm\_aachen, 34 areas & 34 & 36 & 72 & 100\,000 & 1 connectome-guided, 10 random & 1 layout for each of rules (a)--(e) \\
ibm\_berlin, 34 areas & 34 & 50 & 100 & 30\,080 & 1 connectome-guided, 10 random & 1 layout for each of rules (a)--(e) \\
ibm\_berlin, 100 regions & 100 & 150 & 300 & 30\,080 & 1 connectome-guided, 10 random & 4 count-based, 4 proximity, 1 length-standardised, 1 homotopic, 2 random \\
\bottomrule
\end{tabular}
\end{table}

\subsection{Execution on hardware}

The circuits were run through Qiskit Runtime (qiskit 2.6.2, qiskit-ibm-runtime 0.52.1) with the SamplerV2 primitive in batch mode on ibm\_aachen (IBM Heron r3) and ibm\_berlin (IBM Nighthawk r1, 218 couplers, listed by IBM as an exploratory system). Each RZZ rotation was compiled into two controlled-Z (CZ) gates and single-qubit gates on the fixed physical qubits. The number of CZ gates of a circuit is therefore twice the number of couplers (table 1). A few circuits had 2--4 fewer CZ gates, as gates with negligible trained angles were removed in compilation.

Pauli twirling of the two-qubit gates \cite{r34} and XY4 dynamical decoupling, two techniques that modify the executed circuit in order to reduce the effect of hardware noise, were applied. No error mitigation, that is, no correction of the measured bit strings or of the statistics computed from them for gate or readout errors, was applied. The number of shots per circuit was 100\,000 on ibm\_aachen and 30\,080 on ibm\_berlin, where the default delay of 4 ms between shots limited the number of shots (appendix C). All circuits of a configuration were executed with the same settings. The circuits were submitted to the processor in jobs. The shots of each circuit were divided into five parts, and the parts of all circuits executed together were submitted in random order; slow drifts of the processor therefore affected these circuits alike. Preliminary runs with 20\,000 shots per circuit, which included the connectome-guided layout and two of the random layouts of each configuration, preceded the reported runs; their data are not part of the results.

Every job contained two calibration circuits (all qubits prepared in 0, and all qubits prepared in 1), from which the readout error of each physical qubit was estimated. The mean readout error of the qubits of the patches, estimated from these calibration circuits, was 0.6\% on ibm\_aachen and 1.9\% on ibm\_berlin. According to the calibration data published by IBM on 28 November 2026, the qubits of the patches had a median energy relaxation time T1 of 201 \textmu{}s, a median dephasing time T2 of 234 \textmu{}s and a median CZ error of 0.16\% on ibm\_aachen, and a median T1 of 326 \textmu{}s and 331 \textmu{}s, a median T2 of 227 \textmu{}s and 246 \textmu{}s (34-qubit and 100-qubit patch, respectively) and a median CZ error of 0.15\% on ibm\_berlin.

\subsection{Outcome measure}

The outcome measure quantifies the agreement between the pairwise correlation coefficients of the bit strings of a circuit and those of the binary rs-fMRI patterns of the 60 test subjects. Let \(x_{i} \in \{ 0,1\}\) denote the binary activity of region \(i\), and let \(\langle \cdot \rangle\) denote an average over bit strings (for a circuit) or over volumes (for rs-fMRI). For rs-fMRI the averages were taken over all volumes of all subjects of the respective group together (4\,800 volumes per subject). The pairwise correlation coefficient of regions \(i\) and \(j\) is

\begin{equation}
c_{ij} = \frac{\langle x_{i}x_{j}\rangle - \langle x_{i}\rangle\langle x_{j}\rangle}{\sqrt{\langle x_{i}\rangle\left( 1 - \langle x_{i}\rangle \right)\,\langle x_{j}\rangle\left( 1 - \langle x_{j}\rangle \right)}}
\end{equation}

which is the Pearson correlation coefficient of two binary variables. It differs from the pair moment \(C_{ij}\) of section 2.4, which is not normalised. The explained share \(S\) of a circuit is

\begin{equation}
S = 1 - \frac{\sum_{i < j}(c_{ij}^{circ} - c_{ij}^{test})^{2}}{\sum_{i < j}(c_{ij}^{test})^{2}}
\end{equation}

where the coefficients \(c^{circ}\) are computed from the bit strings of the circuit, the coefficients \(c^{test}\) are computed from the binary rs-fMRI patterns of the test subjects, and the sums run over all pairs of regions (561 pairs at 34 areas, 4\,950 at 100 regions), coupled or not. An explained share of 100\% corresponds to equal coefficients for every pair, and 0\% corresponds to a circuit with independent regions; negative values are possible. Two values of \(S\) are reported for each circuit run on hardware. For the hardware explained share, \(c^{circ}\) was computed from the bit strings measured on the processor. For the noise-free explained share, \(c^{circ}\) was taken from the noise-free prediction (section 2.4). For the classical reference models of section 2.8, \(S\) was computed in the same way from samples of the respective model.

Differences between two explained shares are absolute differences and are given in \%. Correlation coefficients were used in place of covariances for the following reason: hardware noise shifts the activity rates and thereby rescales covariances. Results for covariances, and results with a correction for the measured readout error, are given for comparison in supplementary table S1.

The finite number of shots adds sampling noise to the coefficients computed from hardware bit strings, which lowers \(S\) by an amount that depends on the number of shots. This amount was estimated from two random halves \(A\) and \(B\) of the shots of a circuit as

\begin{equation}
\delta = \frac{1}{4}\,\frac{\sum_{i < j}(c_{ij}^{A} - c_{ij}^{B})^{2}}{\sum_{i < j}(c_{ij}^{test})^{2}}
\end{equation}

averaged over 20 random splits. The reported hardware explained share is \(S + \delta\), which makes results obtained with different numbers of shots comparable. The correction \(\delta\) was 0.15\% on ibm\_aachen, 0.5\% on ibm\_berlin at 34 areas and 0.7\% on ibm\_berlin at 100 regions; between the circuits of a configuration it differed by less than 0.03\%.

\subsection{Statistics}

\emph{Bootstrap intervals.} Confidence intervals (CI) for explained shares and for their differences were obtained from 2\,000 bootstrap resamples. For each circuit the shots were permuted randomly once and divided into 20 blocks. In each resample the 60 test subjects and, independently for each circuit, the 20 blocks were resampled with replacement. The correction \(\delta\) of each circuit was estimated from the original shots and added as a constant. The same resampled subjects were used for all circuits within a resample; differences between circuits are therefore paired. For the difference between the connectome-guided layout and the best random layout, the maximum over the ten random layouts was taken within each resample.

\emph{Coupler share and random assignments.} The coupler share \(Q\) of a layout \(q\) is the proportion of the sum of squared pairwise correlation coefficients of rs-fMRI that belongs to the region pairs assigned to coupled qubits,

\begin{equation}
Q(q) = \frac{\sum_{i < j}c_{ij}^{2}\,\mathbf{1}\left\lbrack \left( q(i),q(j) \right) \in E \right\rbrack}{\sum_{i < j}c_{ij}^{2}}
\end{equation}

where the coefficients \(c_{ij}\) are computed from the rs-fMRI of the training subjects or of the test subjects, as stated in each case. A coupler share of 0.18, for example, means that the region pairs that receive a gate account for 18\% of the sum of squared coefficients of all pairs. The coupler share depends only on the layout and on rs-fMRI; it requires neither a trained circuit nor a quantum processor.

The coupler share was used as a measure of layout quality where a large number of layouts was compared and a circuit could not be trained for each of them. This use was checked on the layouts for which circuits were trained (the 15 circuits on each of the two 34-qubit patches and, on the 100-qubit patch, the 11 circuits of the comparison of guided and random layouts): across these circuits, the coupler share computed from the training subjects had a correlation of 0.99 with the noise-free explained share.

The coupler share served two purposes. The first was to test whether a guided layout could have been obtained by chance. For each patch, 100\,000 uniformly random assignments of regions to qubits (random assignments) were drawn, and the coupler shares of the layout and of the random assignments were computed from the training subjects. The permutation p-value of the layout is the proportion of random assignments with a coupler share at least as large as that of the layout, with the layout itself counted. The second purpose was to quantify the variability of the layout search (next paragraph; section 3.3). As a reference for the coupler shares of the single annealing runs, a second set of 100\,000 random assignments was drawn for each patch and for the grid of 200 regions described below, and their coupler shares were computed from the test subjects.

\emph{Variability of the layout search.} The layout search maximises \(F(q)\), the sum of the weights of a rule over the region pairs assigned to coupled qubits (equation (3)). Simulated annealing returns one of a large number of layouts with similar values of \(F(q)\), and these layouts can differ in their coupler share. To quantify the resulting variability, 20 annealing runs with different seeds were performed for each rule on each patch, and the coupler share of each resulting layout was computed from the test subjects. Each of these layouts is the result of a single annealing run, whereas each layout run on hardware is the best of five runs.

\emph{Classical reference models.} Two classical generative models of the binary patterns were fitted to the training subjects, and their explained share was computed from 1\,000\,000 samples per model. In the thresholded Gaussian model \cite{r35}, a multivariate Gaussian variable with a latent correlation matrix is drawn, and a region is active when its component exceeds a threshold specific to the region. The latent correlations were obtained pair by pair from the activity rates and the pairwise correlation coefficients of the binary patterns and the resulting matrix was made positive definite by clipping its eigenvalues and rescaling it to a unit diagonal. This model has one parameter for every pair of regions. The Gaussian graphical model on the couplers is a thresholded Gaussian model with the same thresholds and with a latent precision matrix restricted to the coupled pairs of a given layout; its pairwise parameters therefore belong to the same region pairs as the gates of the circuit with that layout.

\emph{Comparison of rules with layouts as the sample.} The bootstrap interval of a difference between two rules refers to the layouts that were run; it does not include the variation between layouts obtained with the same rule. At 100 regions the difference between the count-based rule and the proximity rule was therefore also tested with the four layouts per rule as the sample (Welch\textquotesingle s t-test, two-sided; Mann--Whitney test, one-sided).

\emph{Replication in a second parcellation.} The classical part of the analysis was repeated with the Schaefer parcellation with 200 regions and the same subjects, split and preprocessing. No processor was used; the regions were assigned to the sites of a hypothetical square grid of 10 $\times$ 20 sites with 370 couplers. Two definitions were added to those of sections 2.2 and 2.5: a proximity rule based on the Euclidean distance between region centroids in MNI space, and homotopic pairs defined as regions with identical labels in the two hemispheres (78 pairs). For each rule 20 single annealing runs were performed and the coupler share was computed from the test subjects; rules were compared by the difference of their mean coupler shares with a Welch interval. Circuits were trained for the best-of-five layout of each rule and for three random layouts, and their noise-free explained share was computed.

\section{Results}

\subsection{Guided versus random layouts}

In each of the three configurations the connectome-guided layout had a higher hardware explained share than each of the ten random layouts on the same qubits and couplers (table 2; figure 3). Its difference from the best random layout was larger on ibm\_berlin, at 34 areas and at 100 regions, than on ibm\_aachen. Ten random layouts provide only a coarse reference distribution; the coupler share of the connectome-guided layout was therefore also compared with that of 100\,000 random assignments on the same patch (section 2.8; supplementary table S2). The proportion of random assignments with a coupler share at least as large as that of the connectome-guided layout was below 0.05 in all three configurations, and at 100 regions no random assignment had a larger coupler share (table 2).

\begin{table}[htbp]
\small
\caption{Guided versus random layouts. Hardware explained share of the connectome-guided layout, with its noise-free explained share in parentheses, and hardware explained share of the ten random layouts. The difference between the connectome-guided layout and the best random layout is given with its 95\% CI (bootstrap over test subjects and shots, section 2.8). Permutation p: proportion of 100\,000 random assignments with a coupler share, computed from the training subjects, at least as large as that of the connectome-guided layout.}\label{tab:2}
\begin{tabular}{@{}
  >{\raggedright\arraybackslash}p{(\columnwidth - 8\tabcolsep) * \real{0.2053}}
  >{\raggedright\arraybackslash}p{(\columnwidth - 8\tabcolsep) * \real{0.1697}}
  >{\raggedright\arraybackslash}p{(\columnwidth - 8\tabcolsep) * \real{0.2256}}
  >{\raggedright\arraybackslash}p{(\columnwidth - 8\tabcolsep) * \real{0.2170}}
  >{\raggedright\arraybackslash}p{(\columnwidth - 8\tabcolsep) * \real{0.1824}}@{}}
\toprule\noalign{}
\begin{minipage}[b]{\linewidth}\raggedright
Configuration
\end{minipage} & \begin{minipage}[b]{\linewidth}\raggedright
Connectome-guided
\end{minipage} & \begin{minipage}[b]{\linewidth}\raggedright
Ten random layouts, mean (range)
\end{minipage} & \begin{minipage}[b]{\linewidth}\raggedright
Guided minus best random (95\% CI)
\end{minipage} & \begin{minipage}[b]{\linewidth}\raggedright
Permutation p
\end{minipage} \\
\midrule\noalign{}
ibm\_aachen, 34 areas & 14.8\% (16.5\%) & 5.3\% (0.8--11.2\%) & 3.6 {[}2.2, 5.0{]}\% & 0.040 \\
ibm\_berlin, 34 areas & 24.3\% (29.2\%) & 5.2\% ($-$2.0--14.0\%) & 10.3 {[}8.6, 11.8{]}\% & 2.3 $\times$ 10\textsuperscript{$-$4} \\
ibm\_berlin, 100 regions & 12.6\% (15.1\%) & 1.2\% (0.1--2.7\%) & 9.9 {[}8.9, 10.6{]}\% & 1 $\times$ 10\textsuperscript{$-$5} \\
\bottomrule
\end{tabular}
\end{table}

\begin{figure}[htbp]
\centering
\includegraphics[width=\linewidth]{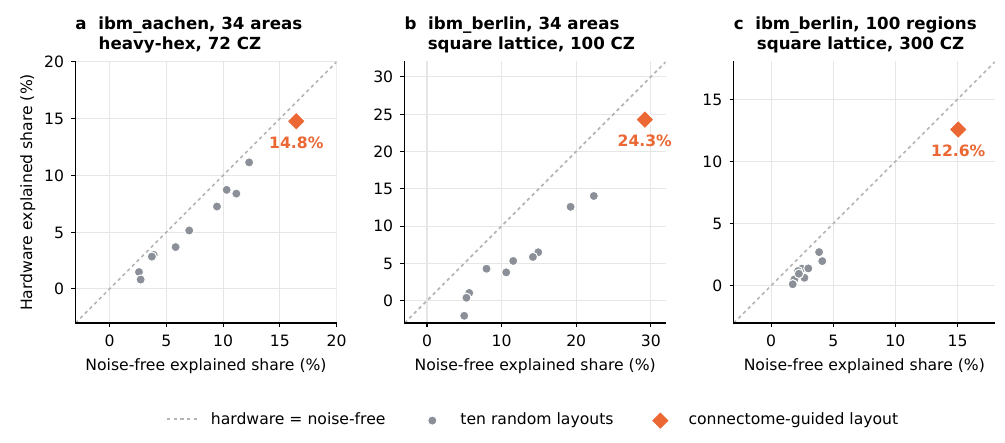}
\caption{\textbf{Connectome-guided layouts outperform random layouts on hardware.} Hardware explained share against noise-free explained share for the connectome-guided layout and the ten random layouts in the three configurations.}
\label{fig:3}
\end{figure}

The hardware explained shares followed the noise-free explained shares (figure 3; supplementary table S3): across the eleven circuits of each configuration the Pearson correlation between the two was 0.99 on ibm\_aachen, 0.98 on ibm\_berlin at 34 areas and 0.99 on ibm\_berlin at 100 regions. For the connectome-guided layout, the hardware explained share was 0.90 of the noise-free explained share on ibm\_aachen and 0.83 on ibm\_berlin at both resolutions (table 2). For the random layouts this ratio was lower (0.44 for their mean on ibm\_berlin at 34 areas, where their mean noise-free explained share was 11.7\%). The loss of explained share caused by hardware noise was of similar absolute size for the connectome-guided layout and for the random layouts (ibm\_berlin, 34 areas: 4.9\% and 3.7--8.4\%, respectively); relative to the small noise-free explained share of the random layouts, the same loss is a larger proportion. For the circuit with the connectome-guided layout, hardware noise increased the proportion of active bits from 6.7--6.8\% in the noise-free predictions of the three configurations to 9.0\% on ibm\_aachen, and to 13.0\% (34 areas) and 14.2\% (100 regions) on ibm\_berlin.

\subsection{Comparison of layout rules}

Regions that are spatially close are both strongly connected in tractography and strongly correlated in rs-fMRI \cite{r36,r37,r38}. A layout guided by streamline counts could therefore have a high explained share for purely geometric reasons. The count-based rule was compared with the proximity rule, which uses the mean streamline length only, and with the rules that use streamline length or homotopic connections in addition to the streamline count (table 3; figures 4(a) and 5).

\begin{table}[htbp]
\small
\caption{Comparison of layout rules. Hardware explained share, with the noise-free explained share in parentheses. The random row gives the mean of the ten random layouts of table 2. At 34 areas each rule is represented by one layout. At 100 regions the entries of the proximity rule and of the count-based rule are means of four layouts, followed by the range of the hardware explained share over the four layouts. The last column gives the noise-free explained share of circuits trained for a grid of 200 regions (section 2.8; one layout per rule, mean of three random layouts); these circuits were not run on hardware. --, not run.}\label{tab:3}
\begin{tabular}{@{}
  >{\raggedright\arraybackslash}p{(\columnwidth - 8\tabcolsep) * \real{0.2105}}
  >{\raggedright\arraybackslash}p{(\columnwidth - 8\tabcolsep) * \real{0.2120}}
  >{\raggedright\arraybackslash}p{(\columnwidth - 8\tabcolsep) * \real{0.2120}}
  >{\raggedright\arraybackslash}p{(\columnwidth - 8\tabcolsep) * \real{0.2292}}
  >{\raggedright\arraybackslash}p{(\columnwidth - 8\tabcolsep) * \real{0.1364}}@{}}
\toprule\noalign{}
\begin{minipage}[b]{\linewidth}\raggedright
Layout rule
\end{minipage} & \begin{minipage}[b]{\linewidth}\raggedright
ibm\_aachen, 34 areas
\end{minipage} & \begin{minipage}[b]{\linewidth}\raggedright
ibm\_berlin, 34 areas
\end{minipage} & \begin{minipage}[b]{\linewidth}\raggedright
ibm\_berlin, 100 regions
\end{minipage} & \begin{minipage}[b]{\linewidth}\raggedright
Grid, 200 regions (noise-free)
\end{minipage} \\
\midrule\noalign{}
Random & 5.3\% (6.9\%) & 5.2\% (11.7\%) & 1.2\% (2.7\%) & 1.2\% \\
Proximity & 14.5\% (15.6\%) & 13.7\% (16.9\%) & 9.6\% (10.1\%); 7.5--11.5\% & 7.1\% \\
Euclidean proximity & -- & -- & -- & 7.4\% \\
Count-based & 14.8\% (16.5\%) & 24.3\% (29.2\%) & 12.5\% (12.7\%); 11.3--13.6\% & 8.6\% \\
Count $\times$ length & 20.6\% (21.8\%) & 14.4\% (19.9\%) & -- & 8.3\% \\
Length-standardised & 25.1\% (28.6\%) & 26.0\% (33.6\%) & 7.6\% (8.9\%) & 6.2\% \\
Homotopic & 38.7\% (40.8\%) & 38.8\% (52.2\%) & 15.8\% (18.6\%) & 9.3\% \\
\bottomrule
\end{tabular}
\end{table}

\begin{figure}[htbp]
\centering
\includegraphics[width=\linewidth]{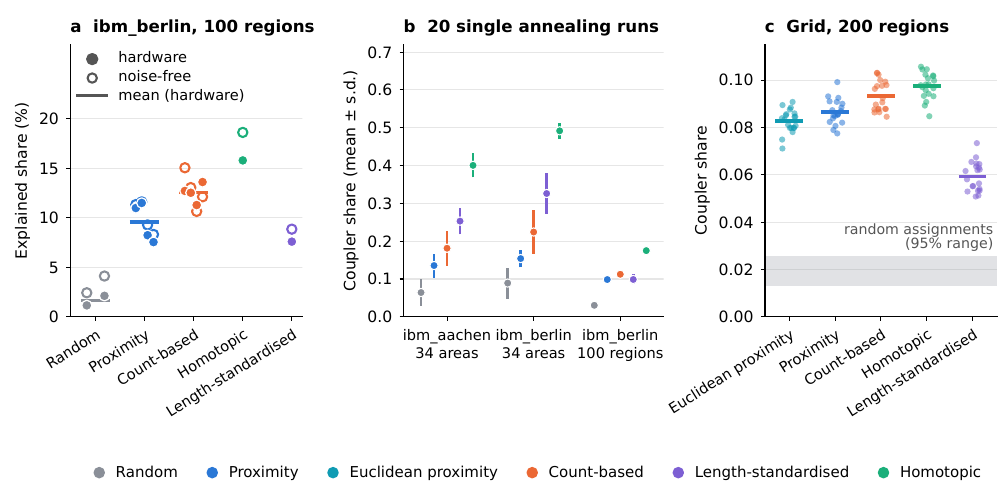}
\caption{\textbf{Layout rules.} (a) Comparison of layout rules on hardware at 100 regions, with four layouts per rule for the count-based and the proximity rule; filled symbols, hardware explained share; open symbols, noise-free explained share; horizontal lines, mean hardware explained share of the layouts shown. One layout each is shown for the homotopic and the length-standardised rule, and two of the ten random layouts (section 2.5). (b) Coupler share, computed from the test subjects, on the three patches: mean $\pm$ standard deviation over 20 single annealing runs per rule and, for Random, over 100\,000 random assignments. (c) Coupler share of the 20 single annealing runs per rule in the 200-region parcellation; lines, means; grey band, 95\% range of random assignments.}
\label{fig:4}
\end{figure}

\begin{figure}[htbp]
\centering
\includegraphics[width=\linewidth]{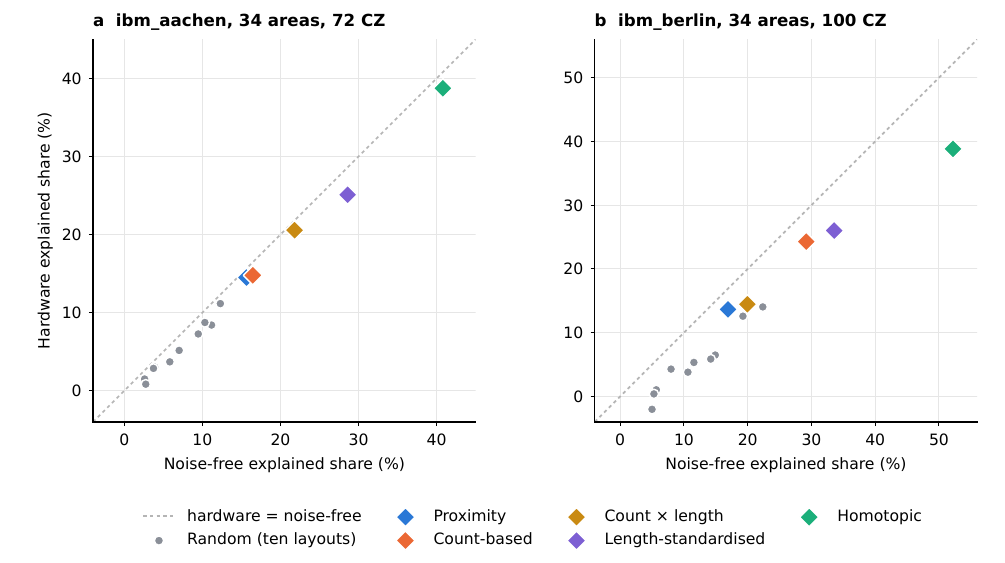}
\caption{\textbf{Layout rules at 34 areas.} Hardware explained share against noise-free explained share for the ten random layouts and one layout per rule on the two processors; dashed line, equal hardware and noise-free explained share.}
\label{fig:5}
\end{figure}

\emph{Streamline count and spatial proximity.} At 100 regions the count-based layouts had a higher mean hardware explained share than the proximity layouts, and both were several times higher than the random layouts (table 3). For two of the four count-based layouts the hardware explained share was higher than the noise-free explained share (11.3\% against 10.6\%, and 13.6\% against 12.1\%; supplementary table S3), which accounts for the similar hardware and noise-free means of this rule in table 3; the explained share is not a monotonic function of hardware noise. The difference between the count-based and the proximity layouts was 2.9\% (95\% CI {[}2.4, 3.4{]}; bootstrap over test subjects and shots). This interval does not include the variation between layouts of the same rule. With the four layouts per rule as the sample, three of the four count-based layouts had a higher hardware explained share than all four proximity layouts (Mann--Whitney test, one-sided p = 0.03; Welch\textquotesingle s t-test, two-sided p = 0.05). Most of the difference between the count-based and the random layouts was thus already obtained with proximity alone. At 34 areas, where each rule was represented by one layout, the count-based layout exceeded the proximity layout on ibm\_berlin (difference 10.6\%; 95\% CI {[}9.0, 12.2{]}) but not on ibm\_aachen (difference 0.3\%; 95\% CI {[}$-$0.8, 1.4{]}); this inconsistency is examined in section 3.3.

\emph{Homotopic connections.} Functional coupling between corresponding regions of the two hemispheres is the strongest in the cortex \cite{r39}, whereas tractography estimates these long callosal connections poorly \cite{r12}; a count-based layout therefore rarely assigns homotopic pairs to coupled qubits. The homotopic layout had the highest explained share in all three configurations and in the noise-free results at 200 regions (table 3; figures 4(a) and 5). At 100 regions its hardware explained share exceeded that of the best of the four count-based layouts by 2.2\% (95\% CI {[}1.3, 3.1{]}). The gain was largest at 34 areas, where the 17 homotopic pairs (3\% of all pairs) account for 43\% of the sum of squared pairwise correlation coefficients of the rs-fMRI of the test subjects, and smallest at 200 regions, where the 78 homotopic pairs account for 5.7\%. In the homotopic layouts run on hardware, 14 of the 17 homotopic pairs were assigned to coupled qubits on ibm\_aachen and 16 of the 17 on ibm\_berlin at 34 areas, and all 41 at 100 regions.

\emph{Streamline length.} The length-standardised layout had a higher explained share than the count-based layout at 34 areas and a lower one at 100 and at 200 regions (table 3); length standardisation is therefore not considered a general improvement. The count $\times$ length layout showed no consistent difference from the count-based layout.

\subsection{Variability of the layout search and number of regions}

A single layout may not be representative of its rule (section 2.8). The coupler share was therefore computed from the test subjects for 20 single annealing runs per rule on each patch, and on a grid of 200 regions in a second parcellation (section 2.8; table 4; figures 4(b) and 4(c); supplementary tables S2 and S4).

\begin{table}[htbp]
\small
\caption{Coupler share of the layouts from 20 single annealing runs per rule (section 2.8; mean $\pm$ standard deviation), computed from the test subjects. Random: 100\,000 random assignments. Upper reference: one layout obtained with the squared pairwise correlation coefficients of the rs-fMRI of the training subjects as the weight \(w_{ij}\) (best of eight annealing runs of 600 sweeps). The 200 regions of the second parcellation were assigned to a grid of 10 $\times$ 20 sites with 370 couplers. --, not computed.}\label{tab:4}
\begin{tabular}{@{}
  >{\raggedright\arraybackslash}p{(\columnwidth - 8\tabcolsep) * \real{0.2131}}
  >{\raggedright\arraybackslash}p{(\columnwidth - 8\tabcolsep) * \real{0.1862}}
  >{\raggedright\arraybackslash}p{(\columnwidth - 8\tabcolsep) * \real{0.1844}}
  >{\raggedright\arraybackslash}p{(\columnwidth - 8\tabcolsep) * \real{0.2100}}
  >{\raggedright\arraybackslash}p{(\columnwidth - 8\tabcolsep) * \real{0.2062}}@{}}
\toprule\noalign{}
\begin{minipage}[b]{\linewidth}\raggedright
Layout rule
\end{minipage} & \begin{minipage}[b]{\linewidth}\raggedright
ibm\_aachen patch, 34 areas
\end{minipage} & \begin{minipage}[b]{\linewidth}\raggedright
ibm\_berlin patch, 34 areas
\end{minipage} & \begin{minipage}[b]{\linewidth}\raggedright
ibm\_berlin patch, 100 regions
\end{minipage} & \begin{minipage}[b]{\linewidth}\raggedright
Grid, 200 regions
\end{minipage} \\
\midrule\noalign{}
Random & 0.06 $\pm$ 0.04 & 0.09 $\pm$ 0.04 & 0.030 $\pm$ 0.008 & 0.019 $\pm$ 0.003 \\
Proximity & 0.14 $\pm$ 0.03 & 0.15 $\pm$ 0.02 & 0.099 $\pm$ 0.009 & 0.087 $\pm$ 0.005 \\
Euclidean proximity & -- & -- & -- & 0.083 $\pm$ 0.005 \\
Count-based & 0.18 $\pm$ 0.05 & 0.22 $\pm$ 0.06 & 0.112 $\pm$ 0.011 & 0.093 $\pm$ 0.006 \\
Count $\times$ length & 0.23 $\pm$ 0.04 & 0.26 $\pm$ 0.05 & 0.112 $\pm$ 0.010 & 0.089 $\pm$ 0.006 \\
Length-standardised & 0.25 $\pm$ 0.04 & 0.33 $\pm$ 0.05 & 0.099 $\pm$ 0.013 & 0.059 $\pm$ 0.006 \\
Homotopic & 0.40 $\pm$ 0.03 & 0.49 $\pm$ 0.02 & 0.175 $\pm$ 0.008 & 0.097 $\pm$ 0.005 \\
Upper reference & 0.52 & 0.61 & 0.28 & -- \\
\bottomrule
\end{tabular}
\end{table}

For the count-based and the proximity rule the standard deviation across runs was 15--26\% of the mean at 34 areas, and 6--10\% of the mean at 100 and at 200 regions (table 4). At 34 areas, 14 of the 20 count-based runs on each patch, and 7 (ibm\_aachen patch) and 2 (ibm\_berlin patch) of the 20 proximity runs, yielded a coupler share above the 97.5th percentile of the random assignments. One layout per rule, as run on hardware at 34 areas, is therefore not sufficient to rank these two rules, which accounts for the inconsistent result at 34 areas in section 3.2. At 100 and at 200 regions every run of every rule yielded a coupler share above the 97.5th percentile of the random assignments. The hardware comparison of the two rules with four layouts per rule was for this reason performed at 100 regions.

At 200 regions the differences between the count-based, the proximity and the homotopic rule agreed with those at 100 regions. The mean coupler share of the count-based rule exceeded that of the proximity rule (difference 0.007; 95\% CI {[}0.003, 0.010{]}) and that of Euclidean proximity, which uses no tractography (difference 0.011; 95\% CI {[}0.007, 0.014{]}), and the homotopic rule exceeded the count-based rule (difference 0.004; 95\% CI {[}0.0004, 0.008{]}). The subjects were the same at all resolutions; the results at 200 regions therefore test robustness to the choice of parcellation and do not constitute an independent sample. At 100 regions the homotopic rule attained 63\% of the upper reference without the use of rs-fMRI (table 4).

\subsection{Classical reference models}

The thresholded Gaussian model, which has a parameter for every pair of regions, had an explained share of 99\% at both resolutions (table 5), in agreement with earlier findings that rs-fMRI is close to linear and Gaussian at this scale \cite{r40,r41,r42} (appendix A). A circuit restricted to the couplers of a patch is therefore not expected to describe the binary rs-fMRI patterns better than classical models. The quantity of interest in this study is the explained share that such a circuit attains with 36--150 coupled pairs, and its dependence on the layout.

\begin{table}[htbp]
\small
\caption{Explained share of the classical reference models and noise-free explained share of the circuit with the connectome-guided layout, for the test subjects. The pairwise parameters of the Gaussian graphical model belong to the coupled pairs of the same layout. Ratio: circuit divided by Gaussian graphical model.}\label{tab:5}
\begin{tabular}{@{}
  >{\raggedright\arraybackslash}p{(\columnwidth - 8\tabcolsep) * \real{0.3496}}
  >{\raggedright\arraybackslash}p{(\columnwidth - 8\tabcolsep) * \real{0.1928}}
  >{\raggedright\arraybackslash}p{(\columnwidth - 8\tabcolsep) * \real{0.2259}}
  >{\raggedright\arraybackslash}p{(\columnwidth - 8\tabcolsep) * \real{0.1473}}
  >{\raggedright\arraybackslash}p{(\columnwidth - 8\tabcolsep) * \real{0.0844}}@{}}
\toprule\noalign{}
\begin{minipage}[b]{\linewidth}\raggedright
Configuration
\end{minipage} & \begin{minipage}[b]{\linewidth}\raggedright
Thresholded Gaussian, all pairs
\end{minipage} & \begin{minipage}[b]{\linewidth}\raggedright
Gaussian graphical model on the couplers
\end{minipage} & \begin{minipage}[b]{\linewidth}\raggedright
Circuit, noise-free
\end{minipage} & \begin{minipage}[b]{\linewidth}\raggedright
Ratio
\end{minipage} \\
\midrule\noalign{}
ibm\_aachen patch, 34 areas & 99.2\% & 18.9\% & 16.5\% & 0.87 \\
ibm\_berlin patch, 34 areas & 99.2\% & 37.6\% & 29.2\% & 0.78 \\
ibm\_berlin patch, 100 regions & 98.9\% & 21.6\% & 15.1\% & 0.70 \\
\bottomrule
\end{tabular}
\end{table}

Under the same restriction to the coupled pairs, the Gaussian graphical model had a higher explained share than the circuit in all three configurations (table 5); for the proximity, length-standardised and homotopic layouts at 34 areas the ratio of the two explained shares was 0.81--0.93 (supplementary table S5). The difference follows from remark 2: in the graphical model correlations propagate along paths of coupled pairs, whereas a single layer of commuting gates produces correlations only between pairs that are coupled or share a neighbour. The graphical model therefore quantifies the gain that a second layer of gates, applied after the first to a different set of qubit pairs, could provide (section 5). The distribution of the number of simultaneously active areas, which depends on interactions of all orders, was not reproduced on hardware (appendix D).

\subsection{Robustness}

Two preprocessing choices were varied: the activity threshold and global signal regression (table 6; supplementary table S6).

\begin{table}[htbp]
\small
\caption{Robustness to preprocessing. Noise-free explained share for the layouts of the ibm\_aachen patch at 34 areas, with the circuits trained separately for each condition. Random: range of three random layouts. GSR, global signal regression.}\label{tab:6}
\begin{tabular}{@{}
  >{\raggedright\arraybackslash}p{(\columnwidth - 10\tabcolsep) * \real{0.2542}}
  >{\raggedright\arraybackslash}p{(\columnwidth - 10\tabcolsep) * \real{0.1402}}
  >{\raggedright\arraybackslash}p{(\columnwidth - 10\tabcolsep) * \real{0.1359}}
  >{\raggedright\arraybackslash}p{(\columnwidth - 10\tabcolsep) * \real{0.1606}}
  >{\raggedright\arraybackslash}p{(\columnwidth - 10\tabcolsep) * \real{0.1649}}
  >{\raggedright\arraybackslash}p{(\columnwidth - 10\tabcolsep) * \real{0.1443}}@{}}
\toprule\noalign{}
\begin{minipage}[b]{\linewidth}\raggedright
Condition
\end{minipage} & \begin{minipage}[b]{\linewidth}\raggedright
Random
\end{minipage} & \begin{minipage}[b]{\linewidth}\raggedright
Proximity
\end{minipage} & \begin{minipage}[b]{\linewidth}\raggedright
Count-based
\end{minipage} & \begin{minipage}[b]{\linewidth}\raggedright
Length-standardised
\end{minipage} & \begin{minipage}[b]{\linewidth}\raggedright
Homotopic
\end{minipage} \\
\midrule\noalign{}
Threshold 1.5, GSR (main analysis) & 2.7--12.3\% & 15.6\% & 16.5\% & 28.6\% & 40.8\% \\
Threshold 1.0, GSR & 3.7--12.3\% & 15.9\% & 16.7\% & 26.0\% & 33.9\% \\
Threshold 2.0, GSR & 2.1--14.3\% & 14.4\% & 13.7\% & 31.9\% & 50.9\% \\
Threshold 1.5, no GSR & 5.9--8.5\% & 11.7\% & 12.3\% & 11.7\% & 16.2\% \\
\bottomrule
\end{tabular}
\end{table}

The order of the homotopic, the length-standardised and the count-based layout was preserved when the threshold was changed from 1.5 to 1.0 or 2.0; at the threshold of 2.0 the count-based layout did not exceed the proximity layout (table 6). Global signal regression had a larger effect. Without it, a component common to all regions dominates the pairwise correlation coefficients, and a small number of couplers between individual pairs of regions cannot represent this component; the explained shares of all guided layouts were then lower and closer to those of the random layouts. Global signal regression, or another treatment of the global component, is therefore regarded as part of the method.

\section{Discussion}

We have shown on two superconducting processors with different coupling graphs that independent prior knowledge about the data can determine the layout of a quantum generative model, and that the benefit is large and persists under hardware noise. With circuit shape, gate count, physical qubits and noise held identical, assigning brain regions to qubits according to the structural connectome yielded an explained share about three to ten times that of random layouts, at 34 and at 100 qubits, with up to 300 CZ gates and no error mitigation. A comparison of layout rules showed that the gain exceeds that obtained from spatial proximity, and results followed classical predictions. To our knowledge this is the first hardware study in which prior knowledge about the data is tested as a layout rule against noise-matched controls, and the first quantum generative model of neuroimaging data.

\textbf{Layout as the central design decision.} In a single-layer IQP circuit correlations exist only between qubits that are coupled or share a neighbour (remark 2); performance therefore depends primarily on the pairs of variables that the couplers connect and far less on the values of the trained angles. Layout thereby becomes a combinatorial problem that can be solved and evaluated before any circuit is trained or run, and it explains the size of the effect that we observe. Recent demonstrations of classically trained IQP models report fidelity to the trained distribution on natural or compiler-chosen layouts \cite{r5,r6,r7}. Our controls show that, under otherwise identical conditions, the assignment of variables to qubits changes the explained share by up to an order of magnitude. Reports of model quality on hardware should therefore state how variables were assigned, and wherever the data come with an interaction graph, that graph should inform the assignment.

\textbf{Contribution of anatomical information.} Much of the benefit of the connectome is geometric, as expected from the dominant role of distance in both structural and functional connectivity \cite{r10,r36,r37}: at 100 regions a layout based on proximity alone achieves most of the gain over random layouts. Streamline counts improve on it, on hardware at 100 regions and classically at 200 regions against two definitions of proximity, including one that uses no tractography. The most valuable anatomical prior was the set of homotopic connections, which are known to exist and to show the strongest functional coupling, but tractography underestimates them \cite{r12}; placing them on couplers yielded the best layouts at every resolution. That homotopic coupling is only partly mediated by callosal fibres \cite{r43,r44,r45} does not diminish its value as a prior. A fixed budget of couplers thus offers a simple, model-based means of quantifying how much of the functional correlation structure a given set of anatomical connections can reproduce, and it identifies the connections whose tractographic weights are least reliable.

\textbf{The role of the hardware and the scope of the claims.} Sampling from general IQP circuits is believed to be classically hard \cite{r46}, but the circuits used here are sparse and shallow and can be simulated classically, as is true of noisy IQP circuits under broad conditions \cite{r47,r48}; we claim no computational advantage. The study thereby serves as a benchmark: every hardware result has a classical prediction, and agreement between the two (correlation of 0.98 to 0.99 across the circuits of every configuration, and 83--90\% of the predicted explained share retained by the connectome-guided layouts) shows that trained structure is preserved on present devices at 100 qubits and 300 entangling gates. Success is defined by held-out data from a scientific domain and not by fidelity to a simulator, and the control isolates one design decision under identical noise. A thresholded Gaussian model with all pairwise couplings describes these data almost completely, in agreement with work showing that linear Gaussian models account for rs-fMRI statistics at this scale \cite{r40,r42,r49,r50,r51}, and a classical graphical model on the same couplers provides a classical reference for a single layer of gates. The value of the quantum model here lies in the extensions that it enables rather than in accuracy on this dataset.

\textbf{Limitations.} The layout rules other than the count-based rule were first examined after the test-subject results were known; the replication at 200 regions used the same subjects in a different parcellation. The count-based and the proximity rule were compared with four layouts each on hardware, and the other rules with one layout each; the difference between count and proximity is therefore established for these layouts and supported, though not precisely bounded, for the rules in general. One dataset and one family of parcellations were used; the Schaefer atlas is not homotopic by construction, and homotopic pairs were defined by matching labels. Results depend on global signal regression. No error mitigation was applied. A routed circuit that was run in a preliminary test (appendix C) had a higher hardware explained share than the routing-free connectome-guided layout on the same processor (25\% against 14.8\%); the two circuits differ in the number of coupled pairs and in the number of shots, and a comparison under matched conditions was not performed.

\section{Conclusion}

Independent prior knowledge about the data, here the structural connectome, was used to assign variables to qubits in a quantum generative model whose circuit structure is fixed by the coupling graph of the processor. On two IBM processors, at 34 and 100 qubits and with up to 300 CZ gates, connectome-guided layouts yielded an explained share about three to ten times that of random layouts under identical noise. Layouts based on streamline counts exceeded layouts based on spatial proximity, and the addition of homotopic connections yielded the highest explained share. The hardware results agreed with classical predictions, and the ordering of the layout rules was reproduced in a second parcellation. The novelty of the work lies in the controlled test of data-informed layout on hardware and in the structural properties that explain why layout determines the performance of single-layer IQP circuits.

Three extensions follow directly. First, a second commuting layer with a different pairing, or interleaved non-commuting layers, would allow correlations to propagate beyond shared neighbours; the classical reference in section 3.4 suggests that the explained share at 100 regions could increase by more than 40\% in relative terms, and such circuits leave the regime that is trivially simulable, where the question whether classical training remains efficient is open \cite{r30}. Second, the layout principle applies to any scientific data with a known interaction graph, such as gene-regulatory networks, protein contacts or sensor networks. Third, in neuroimaging the same coupler-budget analysis can be applied to patient groups, to ask whether altered structural connectivity predicts which functional couplings are lost, and processors with faster repetition and lower readout error should make whole-pattern statistics measurable.

\section*{Acknowledgments}

\textbf{Acknowledgements.} This work was supported by the EU's Horizon Europe Programme under the Grant agreement No. 101136607 (CLARA Project), and was co-funded by the EU from the Operational Programme Jan Amos Komenský (OP JAK) (project ``Center for Artificial Intelligence and Quantum Computing in System Brain Research'', reg. no. CZ.02.01.01/00/23\_029/0008437). This research was supported by the Quantum Innovation Center (QIC) project under the Consortium Agreement for the Use of Quantum Technology Services No. UO/09/007/2025. M.N. was supported by the Czech Science Foundation (grant No. 25-18359M).

Data were provided {[}in part{]} by the Human Connectome Project, WU-Minn Consortium (Principal Investigators: David Van Essen and Kamil Ugurbil; 1U54MH091657) funded by the 16 NIH Institutes and Centers that support the NIH Blueprint for Neuroscience Research; and by the McDonnell Center for Systems Neuroscience at Washington University.

\textbf{Use of AI tools.} Claude (Anthropic) was used for English language editing and coding assistance. The author takes full responsibility for the content.

\textbf{Competing interests.} None declared.

\section*{Data availability statement}

\textbf{Data.} The parcellated BOLD time series and structural connectomes are available from EBRAINS (doi:10.25493/F9DP-WCQ and doi:10.25493/NVS8-XS5) under the terms of the HCP data use agreement. Raw measurement outcomes of all hardware jobs (one file of bit strings per circuit), calibration measurements, job identifiers, trained angles, physical-qubit assignments and classical predictions are in the code repository.

\textbf{Code.} All code and result tables are available at github.com/NemyLab/connectome-born-machine and are archived on Zenodo (version 1.0.2, doi: 10.5281/zenodo.24788801).

\section*{Ethical statement}

This study used open-access data from the Human Connectome Project (HCP), WU-Minn Consortium, in the processed form of parcellation-based connectomes and regional BOLD signals released on EBRAINS (Domhof et al., 2021; doi:10.25493/NVS8-XS5; doi:10.25493/F9DP-WCQ). The original data collection was approved by the Washington University Institutional Review Board, and all participants provided written informed consent. The data were used in accordance with the WU-Minn HCP Open Access Data Use Terms. No new data were collected from human participants, and no additional ethical approval was required for this secondary analysis.

\section*{Author contributions}

\textbf{Milan Nemy:} Conceptualization, Methodology, Investigation, Formal analysis, Writing -- original draft, Writing -- review \& editing.

\clearpage
\section*{Appendix A. Rs-fMRI co-activation is close to Gaussian}

We tested whether binarised rs-fMRI contains statistical structure beyond that of a Gaussian process with the same covariance. Surrogate data were generated for every run by multivariate phase randomisation with amplitude adjustment, which preserves the marginal distributions of the regional signals and, approximately, their covariance and power spectra. Five binary representations were compared on the 20 pilot subjects with four statistics of the number \(K\) of simultaneously active regions (skewness, kurtosis, upper tail) and of triple co-activations. No representation departed from the Gaussian null in more than one statistic. The single consistent departure was in the sparse representations: volumes in which the number \(K\) of active regions was at or above the 99th percentile of \(K\) in the surrogate signals of the same subject (the upper tail of \(K\)) were more frequent in rs-fMRI than in the surrogate signals.

This departure was tested on the 180 subjects not used in the pilot, at 100 regions (table A1).

\setcounter{table}{0}\renewcommand{\thetable}{A\arabic{table}}
\begin{table}[htbp]
\small
\caption{Proportion of volumes in the upper tail of \(K\) in rs-fMRI and in the surrogate signals for three activity thresholds (180 subjects, 100 regions), with the difference and its 95\% CI, the proportion of subjects with a positive difference, and the ratio of the variance of \(K\) in rs-fMRI to that in the surrogate signals.}\label{tab:A1}
\begin{tabular}{@{}
  >{\raggedright\arraybackslash}p{(\columnwidth - 10\tabcolsep) * \real{0.1369}}
  >{\raggedright\arraybackslash}p{(\columnwidth - 10\tabcolsep) * \real{0.1445}}
  >{\raggedright\arraybackslash}p{(\columnwidth - 10\tabcolsep) * \real{0.1436}}
  >{\raggedright\arraybackslash}p{(\columnwidth - 10\tabcolsep) * \real{0.2458}}
  >{\raggedright\arraybackslash}p{(\columnwidth - 10\tabcolsep) * \real{0.1668}}
  >{\raggedright\arraybackslash}p{(\columnwidth - 10\tabcolsep) * \real{0.1625}}@{}}
\toprule\noalign{}
\begin{minipage}[b]{\linewidth}\raggedright
Activity threshold
\end{minipage} & \begin{minipage}[b]{\linewidth}\raggedright
Upper tail of \(K\), data
\end{minipage} & \begin{minipage}[b]{\linewidth}\raggedright
Surrogates
\end{minipage} & \begin{minipage}[b]{\linewidth}\raggedright
Difference (95\% CI)
\end{minipage} & \begin{minipage}[b]{\linewidth}\raggedright
Subjects with positive difference
\end{minipage} & \begin{minipage}[b]{\linewidth}\raggedright
Variance of \(K\), data / surrogates
\end{minipage} \\
\midrule\noalign{}
\(z > 0\) & 1.19\% & 1.04\% & 0.15 {[}0.11, 0.18{]}\% & 72\% & 1.04 \\
\(z > 1.0\) & 1.18\% & 1.02\% & 0.16 {[}0.09, 0.23{]}\% & 58\% & 1.08 \\
\(z > 1.5\) & 1.30\% & 1.02\% & 0.29 {[}0.22, 0.35{]}\% & 73\% & 1.12 \\
\bottomrule
\end{tabular}
\end{table}

The excess persisted after removal of the 5\% of volumes with the largest volume-to-volume signal change in each run and of the volume following each of them, a proxy for head motion (0.35\% against 0.38\% with all volumes, in an analysis in which the surrogate signals were generated before global signal regression), and was unrelated across subjects to the mean signal change (correlation $-$0.14).

The effect is small, about three additional volumes in a thousand. It is largely reproduced when a thresholded Gaussian model is fitted directly to the activity rates and pairwise correlation coefficients of the binary data of the training subjects: for the 60 test subjects the variance of \(K\) is 16.79 in the data and 16.78 in the model, the excess kurtosis is 1.10 in the data and 0.94 in the model, and joint activations of three and four regions are reproduced to within sampling error. Pairwise statistics are therefore an adequate target for these data, and the thresholded Gaussian on all pairs is the appropriate classical reference (99\% explained share).

\section*{Appendix B. Structural properties of single-layer IQP circuits}

Notation as in section 2.3. For a set \(a\) of measured qubits, the expectation of \(Z_{a}\) is the average over uniformly random signs \(s_{k} = \pm 1\) of the product over \(i \in a\) of \(\cos\left( 2\theta_{i} + 2\sum_{k \notin a}\Theta_{ik}s_{k} \right)\). The identity follows by inserting the Hadamard layers, which turn \(Z_{a}\) into \(X_{a}\), and noting that \(X_{a}\) commutes with every term of \(D\) that touches an even number of qubits of \(a\) and anticommutes with the others \cite{r2,r4}.

\emph{Remark 1.} For \(a = \{ i,j\}\) the term \(\Theta_{ij}Z_{i}Z_{j}\) touches two qubits of \(a\) and drops out; hence \(\langle Z_{i}Z_{j}\rangle\) does not depend on \(\Theta_{ij}\). For \(a = \{ i\}\) the same term appears inside the cosine. If \(i\) and \(j\) share no neighbour, the sign variables entering the two factors of \(\langle Z_{i}Z_{j}\rangle\) are disjoint, hence \(\langle Z_{i}Z_{j}\rangle = a_{i}a_{j}\) with \(a_{i} = \cos 2\theta_{i}\prod_{k \neq j}\cos 2\Theta_{ik}\), the mean of qubit \(i\) in the absence of the gate. Averaging over \(s_{j}\) gives \(\langle Z_{i}\rangle = a_{i}\cos 2\Theta_{ij}\), and likewise for \(j\). The connected correlation is therefore \(a_{i}a_{j}\left( 1 - \cos^{2}2\Theta_{ij} \right) = a_{i}a_{j}\sin^{2}2\Theta_{ij}\). It vanishes when either marginal is balanced (\(a = 0\)) and is positive when both qubits are biased in the same direction. The result was verified against exact state-vector simulation.

\emph{Remark 2.} If \(i\) and \(j\) are not coupled and share no neighbour, the two factors of \(\langle Z_{i}Z_{j}\rangle\) depend on disjoint sets of sign variables and the same sets as \(\langle Z_{i}\rangle\) and \(\langle Z_{j}\rangle\), hence \(\langle Z_{i}Z_{j}\rangle = \langle Z_{i}\rangle\langle Z_{j}\rangle\) exactly.

\emph{Remark 3.} With \(H\) unmeasured qubits coupled to measured ones and no gates among measured qubits, conditioning on the signs of the unmeasured qubits leaves a product of single-qubit factors on the measured register. The output distribution is the equal-weight mixture over the \(2^{H}\) sign patterns of product distributions (see also \cite{r32,r33}).

\section*{Appendix C. Design choices}

\textbf{Sparse events and gates between measured qubits.} By remark 1 a gate between two regions creates a correlation in proportion to the imbalance of their marginals. We compared, in simulation on the 100 regions with gates on the strongest 5\% of structural connections, a balanced representation (active when above the run mean) and the event representation (active when \(z > 1.5\)). Both showed a clear advantage of anatomical over rewired connections (event representation: noise-free explained share of 21.2\% against 4.5--7.3\% for ten degree-preserving rewirings and 16.0--17.4\% for ten length-matched controls). The event representation was chosen because gates between measured qubits alone then reach the performance of circuits that also contain one unmeasured qubit per connection; one qubit per region therefore suffices.

\textbf{Unmeasured qubits.} One unmeasured qubit per connection, coupled to its two regions, gave a noise-free explained share of 2--3\% at 100 regions and 5--7\% at 34 areas, far below that of gates between measured qubits, and provided no further gain when combined with them. Such a qubit is active half of the time and cannot generate rare joint events. Four unmeasured qubits coupled to all regions raised the explained share at 100 regions to 60\% in simulation; this design requires 400 long-range gates. The explained shares in this and in the preceding paragraph were computed from covariances (section 2.7) and from 200\,000 random bit strings.

\textbf{Routing.} A 34-area circuit with gates on the strongest connections (at most six per area, 101 gates) has a noise-free explained share of 58\%. Compiled to ibm\_aachen it has 659 CZ gates; each qubit takes part in about 40 of them. On hardware, with 20\,000 shots, regions were active 22\% of the time instead of 6.8\%, the pairwise covariances computed from the hardware bit strings had a correlation of 0.64 with those of the noise-free prediction, and the hardware explained share was 25\%. A control circuit with the gates moved to other area pairs (751 CZ gates), with a noise-free explained share of 15\%, reached 2\%; the ordering of the two circuits was thus preserved, although the explained share was more than halved. The routing-free circuits on the same processor have nine times fewer entangling gates. In a compilation test without execution, a 100-region circuit with gates on 150 region pairs required about 1\,050 CZ gates.

\textbf{Gate set.} The same circuit run with native fractional RZZ gates, which cannot be combined with gate twirling, had 595 two-qubit gates and a correlation with the noise-free prediction of 0.14 (computed from the pairwise covariances). All reported experiments use CZ gates with Pauli twirling.

\textbf{Repetition delay.} On ibm\_berlin a delay of 1 ms between shots instead of the default 4 ms raised the probability of reading an excited qubit as 0 from 2.8\% to 6.8\%. The default was kept.

\section*{Appendix D. Whole-pattern statistics}

The explained share is based on pairwise correlation coefficients. The distribution of the number \(K\) of simultaneously active areas, which depends on interactions of all orders, was examined at 34 areas for the count-based layout on ibm\_aachen. Without noise, the total-variation distance between the distribution of \(K\) of the circuit and that of the rs-fMRI of the test subjects was 0.066, compared with 0.115 for a model of independent areas (table D1). In the hardware bit strings the distribution was dominated by the excess activity produced by hardware noise (mean \(K\) 3.07, against 2.31 in the rs-fMRI of the test subjects), and the distance was 0.187. Whole-pattern statistics were therefore not reproduced on hardware with circuits of this size without error mitigation.

\setcounter{table}{0}\renewcommand{\thetable}{D\arabic{table}}
\begin{table}[htbp]
\small
\caption{Distribution of the number \(K\) of simultaneously active areas at 34 areas (ibm\_aachen patch): mean, variance, proportion of volumes or bit strings with \(K\) of 8 or more, and total-variation distance of the distribution of \(K\) from that of the rs-fMRI of the test subjects.}\label{tab:D1}
\begin{tabular}{@{}
  >{\raggedright\arraybackslash}p{(\columnwidth - 8\tabcolsep) * \real{0.4543}}
  >{\raggedright\arraybackslash}p{(\columnwidth - 8\tabcolsep) * \real{0.1105}}
  >{\raggedright\arraybackslash}p{(\columnwidth - 8\tabcolsep) * \real{0.1224}}
  >{\raggedright\arraybackslash}p{(\columnwidth - 8\tabcolsep) * \real{0.1290}}
  >{\raggedright\arraybackslash}p{(\columnwidth - 8\tabcolsep) * \real{0.1839}}@{}}
\toprule\noalign{}
\begin{minipage}[b]{\linewidth}\raggedright
Source
\end{minipage} & \begin{minipage}[b]{\linewidth}\raggedright
Mean \(K\)
\end{minipage} & \begin{minipage}[b]{\linewidth}\raggedright
Variance
\end{minipage} & \begin{minipage}[b]{\linewidth}\raggedright
\(P(K \geq 8)\)
\end{minipage} & \begin{minipage}[b]{\linewidth}\raggedright
Distance of \(P(K)\) from rs-fMRI of the test subjects
\end{minipage} \\
\midrule\noalign{}
rs-fMRI of the test subjects & 2.31 & 3.31 & 1.08\% & 0 \\
Thresholded Gaussian, all pairs & 2.35 & 3.33 & 1.11\% & 0.009 \\
Count-based circuit, noise-free prediction & 2.29 & 2.56 & 0.42\% & 0.066 \\
Gaussian graphical model, same couplers & 2.35 & 2.69 & 0.57\% & 0.063 \\
Independent areas & 2.35 & 2.19 & 0.19\% & 0.115 \\
Count-based circuit, hardware (ibm\_aachen) & 3.07 & 3.38 & 1.73\% & 0.187 \\
\bottomrule
\end{tabular}
\end{table}

The samples of the classical models (thresholded Gaussian, Gaussian graphical model, independent areas) include the measured readout error of ibm\_aachen; the noise-free prediction of the circuit does not include it and was obtained from 200\,000 samples of a matrix-product-state simulation of the circuit.

\section*{Supplementary material}

Supplementary tables S1 to S6 are provided in a separate file. S1: outcome without normalisation and with readout correction. S2: coupler shares of random assignments, p-values and variability over single annealing runs. S3: every circuit of every configuration (physical qubits, gate count, shots, readout error, activity, hardware and noise-free explained share, correlation with the noise-free prediction). S4: replication at 200 regions (annealing runs, comparisons, trained circuits). S5: classical graphical model on the same couplers for the count-based, proximity, length-standardised and homotopic layouts at 34 areas and for the connectome-guided layout at 100 regions. S6: sensitivity to threshold and global signal regression. All exist as CSV files in the repository.

\end{document}